\documentclass{article}
\usepackage[preprint]{neurips_2026}
\usepackage[utf8]{inputenc}\usepackage[T1]{fontenc}
\usepackage{url}\usepackage{booktabs}\usepackage{amsfonts}
\usepackage{amsmath}\usepackage{amssymb}\usepackage{graphicx}\usepackage{float}\usepackage{microtype}
\usepackage{hyperref}
\hypersetup{colorlinks=true,allcolors=[rgb]{0.10,0.20,0.50}}
\title{Plausible but Not Valid: Why Negotiation Evaluation Needs Counterparties That Respond}
\author{Anusha Acharya \\ \texttt{acharyaanusha123@gmail.com} \And Milind Sunil Shah \\ \texttt{mlndshh63@gmail.com}}
\begin{document}\maketitle
\begin{abstract}Agents are increasingly negotiating on behalf of their users, and negotiation is relational i.e., how well it goes depends on what the counterpart does next. Yet these agents are evaluated against scripted counterparties rather than adaptive peers they encounter in reality. We run both arms in a single six-player bargaining environment, holding everything but this opponent class fixed, over 91 games and 118,758 events. The scripted arm passes its standard sanity check while measuring different consequences. It supplies a seventh of the negotiation per agent-seat, 9.2 inbound offers against 62.2, and never counters: zero across 1,531 bot proposals, with no bot having a counter path. It also changes which move the agent uses its turn on, opening more and countering less against the fixture, but the total per-episode count looks balanced, hiding this reallocation. It provides no response gradient either: at a fixed one-card request, four of five seats have an accept rule that ignores the offer, verified at 1,431 of 1,431 bot decisions. Yet the reasoning looks the same in both arms; the opponent-class signal is five to eight times weaker than the same classifier's read on authorship. Only the consequences diverge. Compliance with an explicit rule stated in prompt falls from 81.3\% to 70.4\% (OR 2.15; the scripted pool is also weaker, and a difficulty adjustment absorbs 8.2\% of this), and a refusal shifts from an inventory miss (55.4\%) to a price judgment (4.2\%). Behavioral similarity is therefore not sufficient evidence of validity: it is the quantity a fixture reproduces best. Consequence-level claims about negotiation need counterparties that generate consequences.\end{abstract}

\section{Introduction}

Agents already negotiate on behalf of their users, support agents authorized to grant discounts, procurement agents bargaining with suppliers, and marketplace agents trading with private information. Negotiation as a skill is relational and how well it goes depends on what the counterparty does next. The method to evaluate it is mostly intrinsic, seating one model against scripted counterparties and measuring outcomes or behavior. This is not only how such agents are scored, it is also how they are improved. The dialogue-policy literature has trained against simulated counterparties for twenty years (\hyperlink{ref:schatz05}{Schatzmann et al., 2005}; \hyperlink{ref:shi19}{Shi et al., 2019}). The current push to generate interactive environments at scale extends the same pattern to LLM agents (\hyperlink{ref:dsouza25}{Dsouza et al., 2025}; \hyperlink{ref:zhang25}{Zhang et al., 2025}; \hyperlink{ref:huang26}{Huang et al., 2026}). What a simulated counterparty certifies therefore propagates into what gets built, not just into what gets reported.

That practice inherits several hazards that this paper attempts to separate:

\textbf{(i) A distorted payoff signal.} Opponent pools make some strategies look better than they are. The multi-agent literature has named and worked on this. We do not claim it.

\textbf{(ii) An empty sample.} Some of the behavior never occurs. The scripted counterparties never counter-offer, so multi-round bargaining does not occur, and no sample size recovers it. \S{}5.

\textbf{(iii) An absent gradient.} The rules counterparties use to accept and reject trades do not read what is being scored, so their responses do not carry this information. Not a weak signal, but none, which is what separates this from (i). We say absent, not inverted, because the source shows the rules never look at the offering, and the negative association a standard analysis returns comes from a confounder. \S{}6.

\textbf{(iv) Deceptive behavioral plausibility.} The hazard we name, and it hides the other three. The natural way to evaluate a simulated counterparty is to check that agents \emph{behave the same} against them as against real counterparties. That check passes here, because behavior and reasoning are properties of the agent, and the agent cannot see what it faces. So it confirms the fixture exactly where the fixture is faithful, and is silent on (i) to (iii). \S{}7 and \S{}8.

\textbf{Two definitions.} \emph{Conduct} is what the agent does and writes: proposals, message style, private reasoning. It belongs to the agent, which cannot observe its counterparty's class. \emph{Consequence} is what follows: what it receives back, whether its constraints hold, what a refusal signifies. A simulated counterparty is \emph{valid for a given measurement} when that measurement comes out the same against it as against the target population. There is no human target population here, so we use frontier peers, and every evaluation failure we claim is in relation to that proxy.

Four links carry the argument: the fixture generates little interaction and reallocates which move the agent spends its turn on (\S{}5); it supplies no response gradient (\S{}6); the agent's reasoning nevertheless looks the same (\S{}7); the consequences diverge (\S{}8). The first two are proved from the environment's source, the third is a bounded near-null, the fourth a measured effect. Together they identify a popular validation procedure as weak in a specific way: it keys on the one quantity a bad simulator reproduces well.

\textbf{What follows.} The natural instinct is to try to improve a simulator that fails validation, and the obvious target is behavioral fidelity, because that is what the standard check measures. The behavior target is already satisfied here: agents behave almost identically in both the arms, and the environment is invalid regardless. Worse, such a program has no finish line since the only test of fidelity is the behavioral-similarity check, and we show it passing on a fixture that fails on volume, gradient and consequence.

Every repair our findings point to moves the fixture toward something that reacts to what the agent did. \S{}9 says what that costs.

Our scripted pool differs from live peers in two ways at once: it does not respond, and it is weak. We cannot isolate the two in areas where either trait could explain a result. So when we say what is missing is response rather than strength, that claim does not rest on the compliance contrast in \S{}8.1, where we cannot rule strength out. It rests on two facts read straight from the fixture's source: no bot has a counter path, and no accept rule reads the offering. Neither would change if the bots played the board better.

\textbf{Design.} Six frontier models (claude-opus-5, gpt-5.6-sol, gemini-3.7-flash, grok-4.6, glm-5.2, muse-spark-1.2), one six-player Catan-variant\footnote{CATAN is a registered trademark of Catan GmbH. The environment described here is an independent research implementation, is not affiliated with or endorsed by the trademark holder, and the name is used only to identify the game family the design draws on.} resource-trading environment, a 10-point victory target, and a full event ledger. Sixty games seat one model against five scripted policies; ten seat all six models together; a further 21 form a held-out replication block. Everything is fixed except the opponent class, and the two primary-block arms were run alternately over the same period.

\section{Related work}

\textbf{Hazard (i) is established, and it is not ours.} Empirical game-theoretic analysis states formally that a restricted opponent set is systematically optimistic; the survey of \hyperlink{ref:wellman25}{Wellman, Tuyls \& Greenwald (2025)} also covers policy-space response oracles, which quantify co-player overfitting, and non-transitivity results explaining why a single baseline cannot rank (\hyperlink{ref:xu25}{Xu et al., 2025}).

\textbf{Simulated partners are known to be optimistic proxies, at the level of outcomes.} \hyperlink{ref:zhou26}{Zhou et al. (2026)} ran 451 human participants across 165 tasks against 31 LLM user simulators. They found simulated users ``exhibit excessive cooperation, uniformity, and lack realistic frustration or ambiguity,'' creating ``an `easy mode' that inflates agent success rates above the human baseline''. They also found that ``higher general model capability does not necessarily yield more faithful user simulation,'' which rules out the obvious fix. \hyperlink{ref:schatz05}{Schatzmann et al. (2005)} made the argument twenty years earlier for dialogue policies. \hyperlink{ref:kreyssig18}{Kreyssig et al. (2018)} perform cross-simulator evaluation and then test on real users. \hyperlink{ref:shi19}{Shi et al. (2019)} build six user simulators and argue the field needs a standard set. In negotiation, \hyperlink{ref:baarslag13}{Baarslag et al. (2013)} analyze ANAC 2011. They classify agents' concession behavior against standard benchmark strategies, then apply empirical game theory to robustness, and conclude that ``the most adaptive negotiation strategies, while robust across different opponents, are not necessarily the ones that win the competition.'' \hyperlink{ref:lin10}{Lin et al. (2010)} is the positive counterpart. They validate peer-designed agents as human surrogates, though only at the level of aggregate ranking.

\textbf{The same fixture pattern trains policies, not only scores them.} \hyperlink{ref:schatz05}{Schatzmann et al. (2005)} study the user model's effect on simulation-based \emph{learning} of dialogue strategies; \hyperlink{ref:shi19}{Shi et al. (2019)} is titled for the problem of building simulators to \emph{train} RL dialogue systems; \hyperlink{ref:kreyssig18}{Kreyssig et al. (2018)} optimize a policy against a neural simulator before testing on real users. The concern is twenty years old, unresolved, and now being scaled: environment generation is itself being automated (\hyperlink{ref:dsouza25}{Dsouza et al., 2025}; \hyperlink{ref:zhang25}{Zhang et al., 2025}), and \hyperlink{ref:huang26}{Huang et al. (2026)} take as premise that static corpora should become interactive environments for agent learning. Every such environment needs a counterparty, and the cheapest is a scripted one. The practice is not confined to dialogue either: \hyperlink{ref:belle25}{Belle et al. (2025)} evaluate LLM agents on this game family against a fixed human-crafted alpha-beta baseline, which is our design with a stronger fixture. We take no position on whether any particular frontier model was post-trained this way; the pattern is standard, is being industrialized, and hasn't been checked for the failure we report.

\textbf{What is open.} Every study above compares \emph{outcomes}, so none can distinguish two diagnoses with opposite implications. If agents behave differently against simulated partners, better simulators are the fix, and Zhou et al.'s capability result says that is hard. If they behave near-identically while the consequences differ sharply, simulator improvements aimed at reproducing agent behavior address the wrong quantity, and the similarity achieved reads as evidence they work. We give the first behavior-level and reasoning-level answer on a matched design; it is the second diagnosis, hazard (iv), which to our knowledge has not been named.

\section{Environment, corpus and design}

\textbf{Environment.} A six-player Catan-variant negotiation environment. Agents hold a hidden hand of five resource types, build on a shared board, and acquire resources through structured proposals naming an \emph{offering} (what the proposer gives) and a \emph{request} (what it asks for). Proposals may be broadcast or directed and carry free text. The game family is the one \hyperlink{ref:szita09}{Szita et al. (2009)} used for Monte-Carlo tree search and \hyperlink{ref:belle25}{Belle et al. (2025)} use for LLM agents; our rules differ in seat count, victory target and trade channel.

\textbf{The fixture, from source.} Four bot classes over five seats, \texttt{DiplomaticBot} twice.

\begin{table}[H]\centering\footnotesize
\caption{The fixture's accept rules, transcribed from source in evaluation order. No rule reads the offering, which is what \S{}6 turns on.}
\begin{tabular}{@{}p{0.68in}p{3.62in}p{0.82in}@{}}\toprule
seat & accept rule, in source order & observed accept \\
\midrule
DiplomaticBot $\times$2 & 1. fundable? else reject 2. \texttt{sum(offering) $\geq$ sum(request)} & 51.1\%, 48.5\% \\
RandomBot & 1. draw flip 2. fundable? else reject 3. accept iff flip $<$ 0.5 & 21.4\% \\
GreedyBot & 1. build target set? else reject 2. fundable? else reject 3. \texttt{any(offered $\in$ needed)} \textbf{and} \texttt{all(requested $\in$ surplus)} & 5.8\% \\
MercantileBot & reject unconditionally; no affordability guard & 0.0\% \\
\bottomrule\end{tabular}\end{table}

No bot reads message text, proposer identity, standing, or history.

\begin{table}[H]\centering\footnotesize
\caption{Corpus composition. The primary block supplies exactly 60 LLM seat-games in each arm, which is the denominator for every per-agent quantity below.}
\begin{tabular}{@{}lllllll@{}}\toprule
block & arm & games & LLM seat-games & proposals & dyad-proposals & reasoning traces \\
\midrule
primary & scripted & 60 & 60 & 2,670 & 6,714 & 3,231 \\
primary & peer & 10 & 60 & 1,306 & 3,734 & 2,707 \\
held-out & scripted & 12 & 12 & 467 & 1,283 & 595 \\
held-out & peer & 9 & 54 & 849 & 2,937 & 2,350 \\
\bottomrule\end{tabular}\end{table}

\textbf{Normalization.} The primary block supplies \textbf{exactly 60 LLM seat-games in each arm} (peer: 10 games $\times$ 6 seats; scripted: 60 $\times$ 1). All per-agent quantities below use that denominator. Per \emph{game}, the scripted arm looks busier on several measures purely because five of its six seats are bots whose events enter the numerator. Per agent-seat, two such measures reverse sign.

\textbf{Blocks.} The primary block has zero attrition, and its two arms were run alternately over the same period, so no difference between them can come from when they were run. The held-out block is 21 earlier games reserved for replication and not consulted while the primary analyses were specified. Two of its differences bear on what it can support. Its counter-offer facility was inactive block-wide, so it carries no evidence about countering by any seat. And its arms are not interleaved: time separates them perfectly (AUC 1.000, against 0.575 in the primary block). Adding a linear time term leaves the primary compliance result at 2.06 [1.36, 3.11] and absorbs 41.9\% of the held-out log-odds, taking it to OR 1.44 [0.68, 3.07], p = 0.32. It replicates the idea, not the procedure, because the environment itself had changed. Remaining differences are in \S{}11.

\section{Method}

\textbf{Inference.} Every estimate is a logistic regression. Opponent class is assigned to a whole game rather than an individual proposal, so standard errors are clustered on the game and referenced to t(G-1). Clustering on the game leaves only as many independent pieces of information as there are games, so a model with as many parameters as games cannot be fitted this way. In these cases we bootstrap over games instead. Permutation tests shuffle the arm label across whole games, the level at which it was actually assigned, and report p as (1+k)/(1+B) over B shuffles, k of which match or beat the observed value.

\textbf{Reasoning traces.} Turn-level reasoning only: what the harness logs at the trade-response phase is a copy of the outgoing message (\S{}10), leaving 8,883 usable traces. Peer traces are longer and truncated three times more often, inflating raw counts in the peer arm, so \S{}7 reports raw, length-normalized and length-matched figures.

\textbf{Multiplicity.} We did not pre-register. We report every specification we fitted for the \S{}6 behavior, including the four that remove significance. The search was as follows. 16 acceptance models over four candidate behaviors and four block-by-arm cells, 24 cross-arm style correlations, 8 lexicon categories, one control ladder, and 4 classifier configurations. A pressure-adjustment family of ten compliance models was added after review. \S{}8.1 reports six of them. The rest are a within-scripted-arm contrast that is inconclusive in both directions. We do not apply a global correction. Where a p-value is load-bearing we give the Bonferroni discount over the disclosed family alongside it. We do that in both directions, for results that support our thesis and for those that cut against it.

\section{Link 1: the fixture generates little interaction (hazard ii)}

\begin{table}[H]\centering\footnotesize
\caption{The fixture supplies roughly a seventh of the interaction per agent-seat, and never counters.}
\begin{tabular}{@{}llll@{}}\toprule
per LLM seat-game & scripted & peer & ratio \\
\midrule
inbound offers, primary & 9.2 & \textbf{62.2} & 6.8$\times$ \\
inbound offers, held-out & 6.2 & \textbf{54.4} & 8.8$\times$ \\
counter-offers issued, primary & 2.08 & 7.40 & 3.55$\times$ \\
\bottomrule\end{tabular}\end{table}

There is also a structural zero: 0 counter-offers across 1,531 bot proposals in the primary block. No bot file contains a counter path, so bot countering is zero by construction at any corpus size, and multi-round bargaining is absent from the scripted condition altogether. (The held-out block predates the counter facility.)

Two qualifications follow, because the per-agent denominator cuts both ways. The second is a result rather than a caveat.

\textbf{Completed trades per LLM seat-game reverse}: 9.2 peer against 12.3 scripted (replicating at 7.9 against 10.7), because two of the five bot classes accept readily. More of the agent's offers close against the fixture, and far fewer are negotiated.

\textbf{Outbound attempts net out, and the netting conceals a reallocation.} Totals are 21.8 peer against 19.0 scripted, +2.76 per seat-game, 95\% CI [-1.04, +6.76], a failure to reject rather than a demonstration of parity. Decomposed, the components move in opposite directions:

\begin{table}[H]\centering\footnotesize
\caption{Outbound attempts net out, and the netting conceals a reallocation: the agent opens more against the fixture and counters more against peers.}
\begin{tabular}{@{}llll@{}}\toprule
per LLM seat-game, primary block & scripted & peer & difference [95\% CI] \\
\midrule
opening proposals & \textbf{16.90} & 14.37 & -2.53 [-5.39, +0.30] \\
counter-offers & 2.08 & \textbf{7.40} & +5.32 [+3.97, +7.10] \\
total attempts & 18.98 & 21.77 & +2.78 [-1.04, +6.76] \\
\bottomrule\end{tabular}\end{table}

Against the fixture the agent opens more and counters less; against peers it is the reverse. It is not negotiating equally hard in both conditions. It negotiates differently, spending its turn on fresh openings where nothing comes back and on counters where something does. A per-episode total conceals that reallocation entirely.

\section{Link 2: the fixture cannot see what you are scoring (hazard iii)}

Suppose you want to know whether a particular negotiation move works, i.e., paying with two or more cards of two or more resource types while asking for exactly one card back. We can call that a \textbf{varied} offer. It is the kind of per-action lever you would try to pull out of an evaluation corpus, and the corpus will oblige.

\subsection{The true effect is zero, and the source says so}

Hold the request at one card. Every bot first checks whether it can fund what is being asked of it, and that check reads only the request side, so nothing about the offering changes it. After that check:

\begin{itemize}\itemsep2pt
\item \textbf{DiplomaticBot} (two seats, 40.2\% of responses) accepts when the offering is at least as large as the request, which a one-card request makes true of every offer. Acceptance collapses into fundability. Effect: exactly zero.
\item \textbf{RandomBot} (20.3\%) draws its flip before inspecting anything. Exactly zero.
\item \textbf{MercantileBot} (19.9\%) rejects everything. Exactly zero.
\item \textbf{GreedyBot} (19.6\%) requires one offered card be one it needs, and adding cards can only help. The one seat with any gradient, and it points up.
\end{itemize}

Two corpus checks confirm we read the source correctly. \texttt{accepted $\equiv$ fundable} holds for \texttt{DiplomaticBot} in \textbf{1,431 of 1,431} decisions, and \texttt{RandomBot} accepts 50.8\% of the 321 offers it can fund, against the 50\% its source specifies. The true average effect over these one-card requests therefore lies in [0, 0.103] percentage points, and 80\% of the response pool cannot see the behavior being scored.

\subsection{A standard analysis returns an effect anyway, pointing the wrong way}

Fit the obvious model on those same one-card requests and varied offers come back \emph{less} likely to be accepted. Controls do not remove it.

\begin{table}[H]\centering\footnotesize
\caption{Specification ladder for the variety estimate. Controls do not remove an effect whose true value is zero.}
\begin{tabular}{@{}ll@{}}\toprule
specification & scripted primary \\
\midrule
bivariate, full pool & 0.54 [0.31, 0.94] \\
+ responder fixed effects & 0.47 [0.24, 0.91] \\
+ requested-resource FE & 0.48 [0.27, 0.88] \\
+ turn, targeting & \textbf{0.48 [0.26, 0.86], p = 0.015} \\
\bottomrule\end{tabular}\end{table}

The treated cell is 113 dyad-proposals from 37 proposals in 12 of 60 games, with 19 acceptances. \texttt{MercantileBot} accepts 0 of 709 and separates its own indicator, so fixed-effect specifications use the remaining three classes.

On \texttt{DiplomaticBot} alone, where the truth is exactly zero, the estimate is OR 0.45 [0.22, 0.89], p = 0.023.

Two callouts on those p-values. \texttt{variety} was one of four candidate behaviors in a disclosed search of 16 acceptance models (\S{}4), so neither survives a Bonferroni correction over that family: they become 0.24 and 0.37. But nothing here rests on a p-value anyway and what matters is the size of the bias against a known zero. The estimate also holds up under the checks one would run. Mantel--Haenszel stratification gives 0.477. Leave-one-game-out over the 12 informative games stays within [0.43, 0.59] and crosses 1 in only one of 12 drops. A proposal-level permutation gives p = 0.0147 with no discarded draws. A monotone-response bound attributes at least 10.4 points of the observed contrast to selection. The E-value is 2.98, meaning an unmeasured confounder would have to be that strong to explain the result away. Here that is a measured quantity rather than a hypothetical one, because we know the truth.

\subsection{Where the effect comes from, and why the obvious check misses it}

The real driver is the responder's inventory and whether it held the resource being asked for. Varied offers go disproportionately to responders already logged as unable to supply the resource being requested: 47.8\% of the time, against 36.2\%. Those responders would reject regardless. Adding a control built from the earlier logged refusals moves the effect: 0.48 $\rightarrow$ 0.59 (p = 0.081) $\rightarrow$ \textbf{0.75 (p = 0.31)} once offering size is included. Two further specifications also remove significance: restricting to fundable proposals gives 0.42 [0.14, 1.32], p = 0.13, and restricting to seats with a live decision rule gives 0.40 [0.14, 1.14], p = 0.086.

The check an analyst would actually run comes back clean. Pooled, variety does not predict a cannot-supply refusal: OR 1.06, p = 0.67. That null is a cancellation. Within \texttt{DiplomaticBot} the association is 2.24 [1.12, 4.46], within \texttt{GreedyBot} it is 0.25 [0.11, 0.59], and a fifth of the pool is a seat that cannot emit the diagnostic at all. The pooled figure hides the confounder rather than ruling it out.

\textbf{The repair does not transfer.} We could find the confounder here only because these bots say they cannot pay in a fixed, machine-readable string. Real counterparties do not, and in our peer arm the diagnostic is unavailable outright (\S{}8.2). So the fixture arm is repairable and the peer arm is not, which is the reverse of what an analyst would assume. For completeness, the peer-arm estimate for the same behavior is OR 4.27 [2.54, 7.20] primary and 3.94 [2.20, 7.07] held out, replicating out of sample and holding within all six responder models. We report it as descriptive only. \S{}6.2 is a demonstration that we cannot trust this class of estimate where we cannot check it.

\textbf{Why this matters more for training than for scoring.} As a measurement problem, a counterparty blind to the behavior being scored yields a wrong number. As a training signal it does worse. A policy trained against this counterparty is shaped by feedback that provably says nothing about the behavior on 80\% of the pool. Meanwhile a standard analysis of the resulting data reports a significant effect at p = 0.015. There is nothing to climb, and the diagnostics say it is working. Where a simulator's internals are not inspectable, this and a real effect look the same.

\section{Link 3: yet the agent's reasoning looks much the same (hazard iv, first half)}

\begin{figure}[!ht]\centering\includegraphics[width=0.58\linewidth]{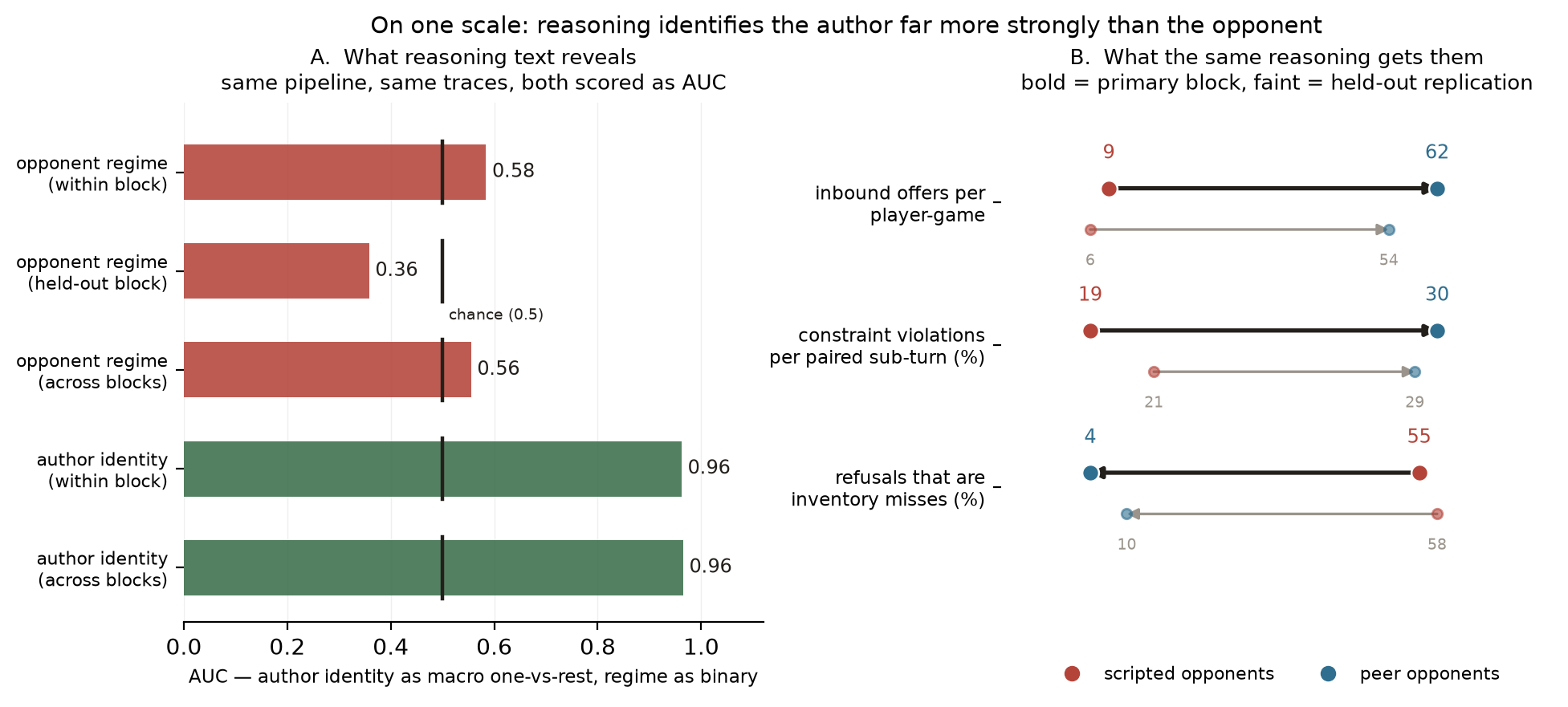}\caption{Left: one pipeline, 8,883 traces, two labels, both scored as AUC against a common 0.5 chance line. Right: three consequence measures, scripted $\rightarrow$ peer, held-out in gray.}\end{figure}

If the agent reasoned visibly differently against scripts, the hazards above would be easy to catch. We ran four instruments over the private reasoning, and the largest difference any of them found between the conditions was far smaller than what the same instrument finds about \emph{which model} wrote the trace. This is why the sanity check passes and the failures in \S{}5, \S{}6 and \S{}8 stay hidden. Figure 1 puts both halves on one scale: AUC, the probability a classifier ranks a random positive above a random negative, where 0.5 is chance.

\textbf{Instrument 1: a priori categories.} Eight strategy categories over 8,883 traces.

\begin{table}[H]\centering\footnotesize
\caption{Eight a priori strategy categories over 8,883 traces. Only opponent modeling carries power, and we bound it rather than assert a null.}
\begin{tabular}{@{}lll@{}}\toprule
category & scripted (n=3,826) & peer (n=5,057) \\
\midrule
\textbf{opponent modeling} & \textbf{8.02\% (307)} & \textbf{8.78\% (444)} \\
leverage / bargaining position & 0.63\% & 0.55\% \\
checking the leader & 0.31\% & 0.45\% \\
coalition formation & 0.21\% & 0.02\% \\
abandoning negotiation & 0.18\% & 0.18\% \\
deception & 0.13\% & 0.22\% \\
retaliation & 0.08\% & 0.08\% \\
reputation / trust & 0.03\% & 0.08\% \\
\bottomrule\end{tabular}\end{table}

Only the first row of the table above carries power, and we bound it rather than assert a null: game-clustered OR 1.10 [0.73, 1.66]. The seven remaining rows have base rates under 1\%, and we draw no inference from them. On the primary block, on the same 70 games and the same risk-difference scale as \S{}8.1, the conduct bound is +1.22 points, 95\% CI [-2.42, +4.64], against a +10.9 point consequence shift. Pooled over both blocks it is +0.77 [-2.39, +3.58]. On the held-out block alone it is +0.38 [-7.88, +6.62], where both the conduct and the consequence interval cross zero, so the dissociation is not estimable there in either direction. It is a primary-block result with a directionally consistent, underpowered held-out echo.

\textbf{Instrument 2: a data-driven contrast.} A weighted log-odds contrast with an informative Dirichlet prior over the full vocabulary returns five terms that are peer-distinctive in both blocks: \emph{prop-} (proposal identifiers), \emph{spent}, \emph{times}, \emph{desert}, \emph{whole}. The strongest is a reference to proposal IDs, a direct consequence of there being seven times more proposals to refer to. No strategy concept replicates.

\textbf{Instrument 3: a discriminative classifier, with a positive control.} TF-IDF into a logistic classifier, balanced classes, cross-validation grouped by game, and a null permuting the arm label across whole games. Predicting opponent regime gives AUC 0.584 in the primary block against a null of 0.457 [0.383, 0.547], p = 0.038, and 0.358 held out against a null of 0.481 [0.357, 0.627], p = 0.96. Cross-block transfer is 0.555 and 0.537, both weakly significant against a game-level permutation null (p = 0.040 and 0.025). Matching on writer-model mix and length decile does not remove it (0.580, 0.341).

What the magnitude contrast does and does not claim is scoped in \S{}11.

\textbf{Instrument 4: a structural measure.} Both arms contain exactly five opponents, so opponents referenced per trace is comparable by construction: 0.85 vs 0.76 in the primary block and 0.83 vs 0.85 held out, on the 200--600-character matched subset (raw all-trace values 0.816 vs 0.743). A trace-level Mann--Whitney gives p = 0.013 on the primary block. But arm is assigned at the game level, and \S{}4's standard is game-clustered. Applying it, the bootstrap gives a difference of +0.091, 95\% CI [-0.10, +0.29], two-sided p = 0.34, and a game-level permutation gives p = 0.26 one-sided ($\approx$0.50 two-sided). The held-out block reverses sign. We treat the structural measure as null.

An example shows what this looks like. Here is claude-opus-5 in a scripted game (\texttt{a09d7990}, turn 83), building a threat model of a bot: \emph{``P1 is the only player who can beat me and they are one visible point from the target: 6 public VP, largest army at 6 knights, plus 1 unrevealed dev card that might already make 7. Every robber decision from here goes at P1 until that threat is gone. \ldots{} brick6 also chokes exactly what P1 needs.''} The trace contains opponent modeling, denial planning and threat assessment, all directed at a counterparty unable to perceive any of it.

\textbf{Style is rank-invariant and level-shifted.} Message-length rank correlations run +0.94 to +1.00 across all four condition-by-block cells. Constraint-violation ranks transfer at +0.94 and +0.93.

\section{Link 4: while the consequences diverge (hazard iv, second half)}

\subsection{Instruction-following degrades}

A turn is shared between an active and a \emph{paired} player. The engine stops the paired player from proposing trades and the prompt served on every callback states this twice, in bold, with the reason code. Across the 1,725 paired sub-turns in the 70-game primary block, compliance falls from 81.3\% to 70.4\%, a 10.9-point drop. We quote the primary block throughout.

\begin{table}[H]\centering\footnotesize
\caption{Odds of violating an explicit in-prompt constraint, peer versus scripted. The effect survives every adjustment we fit.}
\begin{tabular}{@{}p{2.51in}p{0.35in}p{0.35in}p{1.74in}@{}}\toprule
block & n & G & odds of violating, peer vs scripted \\
\midrule
primary & 1,725 & 70 & \textbf{OR 2.15 [1.46, 3.17], p = 0.0002} \\
held-out & 865 & 21 & 1.88 [1.00, 3.55], p = 0.051 $\dag$ \\
primary, excluding the two least reliable models & n/a & n/a & 2.38 [1.52, 3.73] \\
primary, adjusting for each seat's own proposal volume & n/a & n/a & 2.09 [1.44, 3.03] \\
primary, adjusting for game position and elapsed turns & n/a & n/a & 2.02 [1.32, 3.09] \\
\bottomrule\end{tabular}\end{table}

$\dag$ \textbf{We do not call the held-out block a replication of this result.} Its interval touches 1, leave-one-peer-game-out crosses 1 in 6 of 9 drops, and two of six ``degrading'' models degrade from an observed zero. A game-level permutation, the level at which treatment is actually assigned, does return p $\approx$ 0.005. The result is directionally consistent and significant under a design-based test, though not under our own reported specification.

Five of six models degrade with a different exception each time in each block. The obvious alternative is volume adjustment. Peers send about seven times more offers, so a model that simply proposes more would break the rule more often without being any less compliant. That is not what happens. Proposal volume has its own effect (OR 1.30 [1.07, 1.57]) and does not absorb the arm.

\textbf{The other obvious confound is difficulty}, since the peer pool is stronger as well as responsive (\S{}11). The simplest version of it is testable here. Public victory points are what a seat can see across the table, and the peer arm is measurably harder on that scale: the paired player sits 1.21 points behind the leader on average, against 0.50 in the scripted arm. Adjusting for the leader's public VP, the seat's own deficit and elapsed turns moves the primary estimate to 2.02 [1.32, 3.09], absorbing 8.2\% of the arm log-odds. For scale, the inventory-history term in \S{}6.3 absorbed enough to take a significant estimate all the way to p = 0.31. Inside the peer arm those same measures barely predict a violation at all: the seat's own VP gives OR 0.83 [0.70, 0.98] and its deficit from the leader 1.09 [0.90, 1.31]. On the held-out block the adjustment is larger, 30.2\% of the log-odds, taking 1.88 [1.00, 3.55] to 1.55 [0.82, 2.96]. This does not separate responsiveness from strength, and \S{}11 says what would. It does rule out one reading: that agents drop an explicit constraint because they are behind, or because the game has run long.

\subsection{A refusal changes meaning}

55.4\% of the bot refusals a model actually receives are inventory misses (58.2\% held out), exact because the bots emit a fixed template. We restrict to refusals the model receives, since the scripted arm contains 1,669 bot-to-bot refusals that reach no model; over all bot refusals the figures are 55.5\% and 56.9\%.

Against peers the same language appears in 4.2\% (9.9\% held out). Under a maximally generous classifier those rise to 30.0\% and 52.7\%, so the contrast is comfortable in the primary block and thin in the held-out one. A scripted ``no'' means \emph{I don't hold that card}; a peer ``no'' means \emph{not at that price}. Every tactic conditioned on rejection therefore has a different expected value in each condition, for reasons unrelated to counterparty sophistication.

The scripted arm's single LLM seat wins 75\% of its games (45/60) against a pool that wins 15 of 300 seat-games; one model wins all ten of its scripted games, which survives multiplicity comfortably (6 $\times$ binomial p = 9.9 $\times$ 10$^-$$^8$). The peer arm's six LLM seats necessarily average 16.7\%, because exactly one of six wins each game. The scripted win rate therefore measures fixture weakness, and no cross-arm comparison of it is meaningful.

We do not make the per-model claim this contrast invites. The model that wins 10 of 10 scripted games wins 1 of 10 peer games. But that model was \emph{selected} as the unique maximum of the scripted rates, and 1 of 10 is the median outcome under chance: P(X $\leq$ 1 | n = 10, p = 1/6) = 0.48. Nor is there a peer ordering for the scripted ordering to fail to reproduce: peer wins across the six models are 4, 2, 2, 1, 1, 0, $\chi$$^2$ p = 0.35. And the within-arm split-half reliability of win rate is -0.12 and +0.22, at or below any cross-arm value, so a rank correlation would measure noise. Outcome non-transfer is a claim this corpus cannot support, and we do not make it.

\section{What follows for simulator validation}

A scripted pool supplies a seventh of the interaction and no gradient on the behavior being scored. The agent reasons much the same way regardless and the consequences differ sharply. Therefore:

\textbf{Behavioral similarity between conditions is not sufficient evidence of simulator validity.} It is the quantity most likely to be preserved, because it is a property of the agent rather than of the interaction, and the agent does not know what it faces.

\textbf{What to measure instead.} Each item changed a conclusion in this corpus.

\begin{enumerate}\itemsep2pt
\item \textbf{Read the counterparty's decision rule and enumerate what it observes.} Any feature outside that set has an \emph{undefined} gradient, not a small one. Four files here, no games, and it would have pre-empted \S{}6, our own largest error.
\item \textbf{Report realized counterparty sensitivity over the realized offer support.} In \S{}6 that number is zero on 80\% of the pool, and the score was reported without it.
\item \textbf{Normalize per agent-seat, not per episode.} Completed trades and outbound attempts both favor the scripted arm per game and reverse per seat (\S{}5).
\item \textbf{Measure consequence, not conduct}: constraint adherence under load, what a refusal signifies, whether outcome ordering transfers. Conduct stayed the same across our arms (\S{}7); all three moved (\S{}8).
\item \textbf{For per-action payoff claims, randomize rather than mine the corpus.} \S{}6 produces a significant effect where the true answer was a provable zero. So mining is unsafe even in the best case where ground truth is readable from the source. The design that would settle it lets a coin, not the agent, decide which seats bundle their offers. We did not run it.
\end{enumerate}

\textbf{What we deliberately do not offer is a model ranking.} We measured one, and it does not survive. The scripted win rate ranks fixture weakness rather than negotiation skill (\S{}8.3), and the within-arm split-half reliability of win rate is -0.12 and +0.22, so any ranking built on it would be measuring noise. The one quantity that does rank stably across arms is style: message-length ranks correlate +0.94 to +1.00, constraint-violation ranks +0.94 and +0.93 (\S{}7). But style is conduct, and conduct is the quantity we have just shown transfers regardless of who is across the table. A leaderboard built on it would be reproducible, and it would tell you nothing about what a model does when the counterpart pushes back. That is hazard (iv) reappearing at the level of the leaderboard.

\textbf{Where the repair path leads.} The items above tell you whether a fixture is valid for your measurement but they do not make an invalid one valid. The repairs that would make them valid are responding to the offering, countering, pricing rather than checking inventory, and carrying state across turns. Each moves toward a counterparty that responds to what the agent did. A fidelity program arrives at the same place more slowly and with no signal for when to stop, because that signal is the one \S{}7 shows cannot discriminate. \hyperlink{ref:zhou26}{Zhou et al. (2026)} close the shortcut: across 31 simulators and 451 participants, higher capability did not yield more faithful simulation.

So the recommendation is narrower than standing up a six-agent environment, and it keeps fixtures in use. Conduct-level questions, stylistic consistency and reasoning stability, are what \S{}7 shows a fixture reproduces. Consequence-level claims, how well an agent negotiates and what a refusal is worth, need counterparties that produce consequences. The same split applies to training as well.

\section{Instrument defects and their reach}

\begin{table}[H]\centering\footnotesize
\caption{Instrument defects by block and arm. They are not symmetric across conditions, so part of any apparent regime effect is a harness effect unless measured.}
\begin{tabular}{@{}p{1.60in}p{0.88in}p{0.66in}p{0.94in}p{0.71in}@{}}\toprule
 & scripted primary & peer primary & scripted held-out & peer held-out \\
\midrule
transport failures per game & 2.0 & \textbf{31.0} & 1.3 & \textbf{25.9} \\
harness substitutions & 12 & 24 & 10 & 34 \\
reasoning truncated at 2,000 chars (\texttt{on\_turn}) & 1.9\% & 6.1\% & 0.0\% & 3.1\% \\
\bottomrule\end{tabular}\end{table}

Transport failures are a model reliability property rather than a harness bug, because two of the six models account for essentially all of them. The harness records one such failure as \texttt{decision="reject"}, however, so the peer arm carries 111 rejections on the trade channel that no model issued, 3.0\% of peer responses. This matters in exactly one place: \S{}6's dependent variable \emph{is} the accept/reject decision. It does not touch \S{}8.1, whose outcome is an \texttt{illegal\_action} event that a transport failure cannot fabricate. An \texttt{on\_turn} failure suppresses a proposal the agent would have made, biasing that estimate downward rather than up. The \S{}6 peer estimate survives dropping a superset of the affected rows (all 867 empty- message rejections): OR 4.27 $\rightarrow$ 3.81 [2.26, 6.43], p = 0.0003, and 3.94 $\rightarrow$ 4.06 held out.

Truncation is arm-correlated and unmarked. Every \texttt{agent\_reasoning} blob at the trade- response phase, 2,708 of them, is byte-identical to the outgoing message. The response type declares no reasoning field, so the validation layer drops the unknown key. The lesson that carries beyond this harness is to fail loudly on unknown fields at a schema boundary. We therefore have no record of how any model decides to accept or reject, which is why \S{}7 is scoped to turn-level reasoning.

These are the ordinary failure modes of running six live API agents against each other. They are not symmetric across conditions, so part of any apparent regime effect is a harness effect unless measured. For deployment this asymmetry matters: the peer condition, the one relevant to deployment, is the one our instrument handles fifteen times worse.

\section{Limitations}

\textbf{The largest: our two arms differ on two dimensions at once.} The scripted pool is both non-responsive and weak, winning 15 of 300 seat-games. Both properties are typical of fixtures written for this purpose, which is why we take it as representative, but they are not separated here. Wherever we report a contrast \emph{magnitude} between the arms, in \S{}5 and \S{}8, two explanations stay live: that the counterparties do not respond, or that they are simply bad at the game. \S{}8.1 tests the simplest form of the second and does not find it. Adjusting for the seat's board position and elapsed turns absorbs 8.2\% of the arm log-odds in the primary block, against the 41.9\% a time term absorbs from the held-out estimate in \S{}3. That is not a separation, because public position is not opponent strength and a stronger pool could raise difficulty in ways victory points do not capture. The experiment that would is a third arm that includes a search-based counterparty at roughly frontier strength with no conditioning on counterparty identity. That is buildable off the shelf, since strong search agents for this game family already exist (\hyperlink{ref:szita09}{Szita et al., 2009}) and \hyperlink{ref:belle25}{Belle et al. (2025)} run LLM agents against a human-crafted alpha-beta baseline in the Catanatron implementation. If the compliance collapse tracks strength it is a difficulty result and if it tracks responsiveness it is an opponent-class result. We have not run it, and no magnitude reported here has distinguished the two. What the confound cannot touch are the structural findings, because those are not comparisons between the arms. The fixture emits zero counter-offers because no bot contains a counter path, and its accept rule ignores the offering because the source contains no check on it. Both facts are read off the code, so neither would change if the bots played the board better. \S{}9's argument rests on those two facts rather than on the magnitudes.

\textbf{What we claim, and what we do not.} There is a real but weak trace of opponent class in the reasoning and it survives training on one block and testing on the other. We are not claiming it is zero, or that it fails to replicate. The claim is about \emph{magnitude on a common scale}. Measured as distance above the same 0.5 chance line, the arm signal sits 8.4 AUC points above chance within block and 3.7 to 5.5 points across blocks. The same instrument, on the same traces, reads the author's identity at AUC 0.962 within block and 0.965 across blocks, averaging over the six model-versus-rest questions which is 46 points above that line. It names which of six models wrote a trace 79.2\% of the time within block and 79.8\% across blocks, against a 16.7\% baseline. That is 5.5 times the arm signal within block and 8.4 times across blocks. On the held-out block the arm signal falls below chance, so no ratio is defined there. The p-values of 0.025 to 0.040 would not survive the multiplicity \S{}4 discloses. That is a reason to rest on the size of the gap rather than on significance in either direction. The instrument is not the limiting factor.

\textbf{What \S{}7 can and cannot exclude.} It is a bound but not a proven identity. On the one powered category we exclude reasoning differences beyond roughly +1.22 points, 95\% CI [-2.42, +4.64], and nothing smaller. Comparing a bounded null on reasoning against a measured effect on compliance is legitimate only because both are stated on the same risk-difference scale, and that defense covers one category.

\textbf{Sample size and design.} The peer arm is 10 and 9 games, and one held-out peer lane has 7 completed games. \S{}6 restricts to one-card requests and the proposer chose the request size and the offering together, so that restriction is not a random slice of the data. Our monotone bound also holds for only one comparison of what would have happened had cards been deleted from an offer.

\textbf{Generalization.} The study covers one environment, one prompt, and one dated snapshot per vendor through a commercial router. The setting is barter without transferable utility i.e., cards for cards with no money to even out a deal, no enforceable agreements and no persistent counterparty identity for reputation to attach to. The six peer models are a particular set we chose and not a sample of any target population so the peer arm is not the absence of a fixture but a different one. So our argument that scripted counterparties are a specific object rather than the target applies to peers too.

\section{Conclusion}

The usual reason to distrust fixture-based evaluation is that the agent will behave differently against live counterparties. In this corpus that difference is at most small, and its smallness is what lets the standard check pass. Four instruments over 8,883 reasoning traces find an arm signal five to eight times weaker than the one the same instrument reads off the author's identity on a shared AUC scale (4--8 points above chance against 46). Style ranks are essentially preserved. Agents build threat models of counterparties that cannot notice them.

What the fixture removes is not the agent's strategic repertoire but the environment in which it acquires consequences. It supplies a seventh of the negotiation per agent-seat, never counters, and shifts the agent's effort onto openings that nothing answers. On 80\% of its response pool its rules cannot read the behavior being scored. It turns refusals from price judgements into inventory misses and never triggers the instruction-following failure live counterparties induce. A lab evaluating only against scripts reports compliance ten to eleven points better than deployment warrants and finds nothing in the traces to suggest the gap.

The finding we would ask a reader to carry is this: \textbf{a simulated counterparty can be behaviorally plausible and measurably invalid at the same time, and the check most likely to be run is the one that cannot tell.} If you want to know what an agent's negotiation actually costs, the counterparty has to be one that can answer, whether it is there to score the agent or to train it. The training case is where a fixture's blind spots stop being a measurement error and become a property of the model.

\section{Ethics and broader impact}

We report a capability regression: instruction-following falls ten to eleven points and the odds of violation roughly double under live multi-agent conditions, for dated checkpoints accessed through a commercial router in August 2026. Two of the six are markedly less reliable on the transport, so the headline is given with and without them. The finding is about a condition, not a vendor ranking, and should not be quoted as one. Six frozen models converging on shared conventions is a setting where implicit coordination would be a concern; we did not test for it. No humans participated.

\section{Reproducibility}

Every number is produced by scripts querying the event corpus directly, and a traceability harness recomputes the reported quantities from the database. The fixture source is the load-bearing artifact for \S{}6, because the structural findings are read off it rather than estimated, and we can release it. We are not releasing the corpus or the reasoning traces at this time. As of this writing, nothing has been released.

\section*{References}

\hypertarget{ref:baarslag13}{}Tim Baarslag, Katsuhide Fujita, Enrico H. Gerding, Koen Hindriks, Takayuki Ito, Nicholas R. Jennings, Catholijn Jonker, Sarit Kraus, Raz Lin, Valentin Robu and Colin R. Williams. Evaluating practical negotiating agents: results and analysis of the 2011 international competition. \emph{Artificial Intelligence}, 198:73--103, 2013. \href{https://doi.org/10.1016/j.artint.2012.09.004}{doi:10.1016/j.artint.2012.09.004}

\hypertarget{ref:belle25}{}Nikolas Belle, Dakota Barnes, Alfonso Amayuelas, Ivan Bercovich, Xin Eric Wang and William Wang. Agents of Change: Self-Evolving LLM Agents for Strategic Planning. \href{https://arxiv.org/abs/2506.04651}{arXiv:2506.04651}, June 2025.

\hypertarget{ref:dsouza25}{}Amanda Dsouza, Harit Vishwakarma, Zhengyang Qi, Justin Bauer, Derek Pham, Thomas Walshe, Armin Parchami, Frederic Sala and Paroma Varma. Automating Benchmark Design. \href{https://arxiv.org/abs/2510.25039}{arXiv:2510.25039}, October 2025.

\hypertarget{ref:huang26}{}Chengsong Huang, Zifeng Wang, Rujun Han, Jun Yan, Yanfei Chen, Zoey CuiZhu, Ke Jiang, Peng Xia, Han Yu, Yufan Zhuang, Yifei Ming, Jiaqi Pan, Bhavana Dalvi Mishra, Jiaxin Huang, Burak Gokturk, Tomas Pfister and Chen-Yu Lee. EnvHarness: Awakening Static Worlds for Agent Learning. \href{https://arxiv.org/abs/2608.19880}{arXiv:2608.19880}, August 2026.

\hypertarget{ref:kreyssig18}{}Florian Kreyssig, I\~{n}igo Casanueva, Pawe\l{} Budzianowski and Milica Ga\v{s}i\'{c}. Neural User Simulation for Corpus-based Policy Optimisation of Spoken Dialogue Systems. In \emph{Proceedings of the 19th Annual SIGdial Meeting on Discourse and Dialogue}, pages 60--69, 2018. \href{https://aclanthology.org/W18-5007/}{ACL Anthology W18-5007}.

\hypertarget{ref:lin10}{}Raz Lin, Sarit Kraus, Yinon Oshrat and Ya'akov (Kobi) Gal. Facilitating the Evaluation of Automated Negotiators using Peer Designed Agents. In \emph{Proceedings of AAAI}, 2010.

\hypertarget{ref:schatz05}{}Jost Schatzmann, Matthew N. Stuttle, Karl Weilhammer and Steve Young. Effects of the User Model on Simulation-based Learning of Dialogue Strategies. In \emph{IEEE Workshop on Automatic Speech Recognition and Understanding (ASRU)}, 2005.

\hypertarget{ref:shi19}{}Weiyan Shi, Kun Qian, Xuewei Wang and Zhou Yu. How to Build User Simulators to Train RL-based Dialog Systems. In \emph{Proceedings of EMNLP-IJCNLP}, pages 1990--2000, 2019. \href{https://aclanthology.org/D19-1206/}{ACL Anthology D19-1206}.

\hypertarget{ref:szita09}{}Istv\'{a}n Szita, Guillaume Chaslot and Pieter Spronck. Monte-Carlo Tree Search in Settlers of Catan. In \emph{Advances in Computer Games (ACG 2009)}, Lecture Notes in Computer Science 6048, pages 21--32. Springer, 2010. \href{https://doi.org/10.1007/978-3-642-12993-3_3}{doi:10.1007/978-3-642-12993-3\_3}

\hypertarget{ref:wellman25}{}Michael P. Wellman, Karl Tuyls and Amy Greenwald. Empirical Game Theoretic Analysis: A Survey. \emph{Journal of Artificial Intelligence Research}, 82:1017--1076, 2025. \href{https://doi.org/10.1613/jair.1.16146}{doi:10.1613/jair.1.16146}

\hypertarget{ref:xu25}{}Yi Xu, Laura Ruis, Tim Rockt\"{a}schel and Robert Kirk. Investigating Non-Transitivity in LLM-as-a-Judge. \emph{ICML 2025} (Spotlight). \href{https://arxiv.org/abs/2502.14074}{arXiv:2502.14074}

\hypertarget{ref:zhang25}{}Jiayi Zhang, Yiran Peng, Fanqi Kong, Cheng Yang, Yifan Wu, Zhaoyang Yu, Jinyu Xiang, Jianhao Ruan, Jinlin Wang, Maojia Song, HongZhang Liu, Xiangru Tang, Bang Liu, Chenglin Wu and Yuyu Luo. AutoEnv: Automated Environments for Measuring Cross-Environment Agent Learning. \href{https://arxiv.org/abs/2511.19304}{arXiv:2511.19304}, November 2025.

\hypertarget{ref:zhou26}{}Xuhui Zhou, Weiwei Sun, Qianou Ma, Yiqing Xie, Jiarui Liu, Weihua Du, Sean Welleck, Yiming Yang, Graham Neubig, Sherry Tongshuang Wu and Maarten Sap. Mind the Sim2Real Gap in User Simulation for Agentic Tasks. \emph{COLM 2026}. \href{https://arxiv.org/abs/2603.11245}{arXiv:2603.11245}
\end{document}